\documentclass[lettersize,journal]{IEEEtran}
\usepackage{amsmath,amsfonts}
\usepackage{algorithmic}
\usepackage{algorithm}
\usepackage{array}
\usepackage[caption=false,font=normalsize,labelfont=sf,textfont=sf]{subfig}
\usepackage{textcomp}
\usepackage{stfloats}
\usepackage{url}
\usepackage{verbatim}
\usepackage{graphicx}
\usepackage{cite}
\begin{document}
\bstctlcite{BSTcontrol}

\title{Health Management for Networked Collaborative Agents: Bridging Body, Cognition, and Behavior}



\author{Lusha Mo,~\IEEEmembership{Student Member,~IEEE,}
        Fengxiao Tang,~\IEEEmembership{Senior Member,~IEEE,}
        Ming Zhao,~\IEEEmembership{Member,~IEEE,}\\
        Nei Kato,~\IEEEmembership{Fellow,~IEEE}

\thanks{Lusha Mo, Fengxiao Tang (Corresponding author) and Ming Zhao are with Central South University, China; Nei Kato is with Tohoku University, Japan.}}


\maketitle

\begin{abstract}
Networked collaborative agents require health management that considers individual conditions and collaborative dependencies under prevailing network conditions. Heterogeneous observations, limitations of local single indicators, and anomalies spanning dimensions and agents complicate consistent assessment and targeted maintenance. Inspired by a holistic view of human health, this article presents a networked collaborative agent health management framework (NCAHM), organized around bodily, cognitive, and behavioral health, together with information, task, and resource dependencies. These dimensions capture operational reliability, decision quality, and compliance with task and safety constraints. NCAHM organizes heterogeneous evidence into agent health profiles that preserve domain-specific measurements, provenance, context, and temporal validity, with collaborative dependencies. It separately assesses individual dimension health and collaborative constraint satisfaction while identifying insufficient evidence. Cross-dimensional and cross-agent correlation analysis combines temporal, structural, consistency, and constraint relationships to develop candidate explanations of anomaly origins and downstream effects. These explanations guide interventions and checks for local and collaborative recovery, adverse effects, and sustained stability. We validate the framework in networked collaborative warehouse scenarios and discuss key challenges and future directions.

\end{abstract}

\section{Introduction}

Intelligent agents are autonomous systems that perceive information, make decisions, and act toward assigned goals~\cite{lan2026agentnet}. They span software agents that reason, retrieve information, invoke tools, and interact through digital interfaces, as well as embodied agents~\cite{zhang2024building} such as mobile robots that perceive and act with the environment through physical bodies. In networked collaborative systems~\cite{hu2025resource}, these agents exchange observations, delegate tasks, share resources, and coordinate actions toward common objectives~\cite{chen2025internet,ren2026toward}. Their operation depends on local capabilities and other participants’ information. Networks support interactions but can also convey abnormalities to downstream judgments and action~\cite{wang2018stube,xu2025quantum}, while shared-infrastructure constraints and degradation can affect multiple agents simultaneously~\cite{yuan2026latent}. Health management for networked collaborative agents must therefore consider both individual conditions and the networked dependencies shaping collaboration, observability, and maintenance.

Existing research provides complementary foundations~\cite{wang2026agent}. AgentOps~\cite{dong2024agentops} identifies the execution artifacts and runtime information for observing software agents, while reliability studies examine properties beyond task success~\cite{rabanser2026towards}. AgenTracer~\cite{zhang2026agentracer} analyzes execution and reasoning traces to explain failures in LLM-based agentic systems. For embodied agents, recent studies address failure detection and reasoning in robotic manipulation, as well as closed-loop correction and recovery~\cite{zhao2026flare}. Multi-agent diagnosis identify problems in system design, inter-agent coordination, and task verification~\cite{cemri2026multi}. Intervention-driven debugging connects diagnostic hypotheses with executable changes and checks whether they resolve failures~\cite{ma2026dover}. The remaining integration problem is how to connect these capabilities through a common health management perspective, so that evidence about heterogeneous agents, collaborative dependencies, and communication conditions supports consistent assessment and maintenance.

Three challenges hinder comprehensive health management for networked collaborative agents. First, heterogeneous evidence is difficult to interpret consistently across agents, because observations from software, physical, and network components differ in roles, tasks, and validity conditions. Second, local single indicators cannot fully capture individual or collaborative health. Satisfactory performance in one dimension may conceal risks elsewhere, while apparently healthy agents may violate shared task and interaction constraints. Health assessment must distinguish individual abnormalities, collaborative inconsistencies, and insufficient observations. Third, anomalies can propagate across multiple dimensions and agents, complicating diagnostic explanations and maintenance. Selecting interventions and verifying recovery require distinguishing anomaly origins, intermediate state changes, and downstream effects.

\begin{figure*}[!t]
    \centering
    \includegraphics[width=0.86\textwidth]{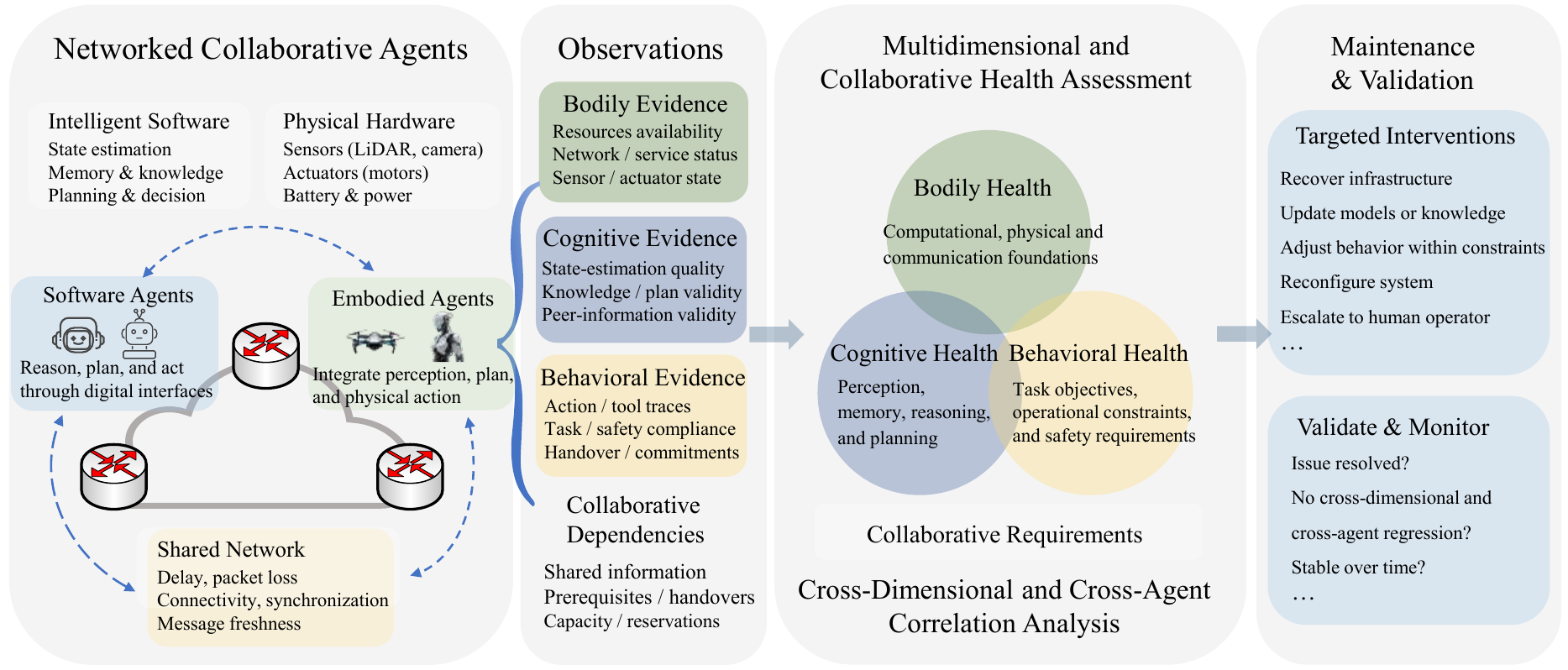}
    \caption{Overview of health management for networked collaborative agents, spanning software agents, embodied agents and shared network systems.}
    \label{fig:intro_overview}
\end{figure*}

We are inspired by the holistic view of human health management, where health is not determined by a single measurement but by interactions among multiple physiological and functional dimensions. Despite diverse embodiments, agents share fundamental similarities: execution resources, internal mechanisms for perception and reasoning, and external behaviors for goal fulfillment. We therefore organize agent health into three complementary dimensions: bodily health, which concerns the computational, physical, and communication foundations supporting operation; cognitive health, which reflects the quality of perception, memory, reasoning, and decision-making; and behavioral health, which evaluates action consistency with task objectives, operational constraints, and safety requirements. As shown in Fig.~\ref{fig:intro_overview}, this perspective enables a unified description across agent embodiments. Health management for networked collaborative agents can be improved by linking local health conditions to collaborative dependencies, followed by further health assessment, correlation analysis, targeted intervention, and validation.

Specifically, this article develops NCAHM, a health management framework for networked collaborative agents, which transforms heterogeneous observations from diverse agents into agent health profiles that retain agent identity, context, provenance, temporal validity, and collaborative dependency. It introduces a multidimensional and collaborative assessment model that maintains independent judgments for individual health dimensions and collaboration requirements, and records insufficient evidence explicitly. To support diagnostic reasoning, the framework traces how anomalies originate in one dimension and propagate to other dimensions and agents through temporal, structural, consistency and constraint-based evidence relationships, thereby generating candidate root-cause explanations. These explanations guide maintenance decisions, followed by verification of local recovery, restored collaboration, and post-maintenance stability.  

In the following sections, we systematically investigate the health define, architecture, advantages and applications of the NCAHM. We first define networked collaborative agent health, including a three-dimensional perspective and collaborative dependencies. Then we describe the main modules of NCAHM, with a focus on multidimensional collaborative assessment and cross-dimensional/agent correlation analysis. Next we highlight the framework advantages and method contributions. Finally, we evaluate health assessment and targeted maintenance in networked collaborative warehouse scenarios, and conclude with open challenges and research directions.

\section{Networked Collaborative Agent Health: Concepts, Dimensions and Dependencies}

Health management for networked collaborative agents must account for both individual health and inter-agent dependencies. This section defines the scope, health dimensions, and collaborative relationships considered in this article.

\subsection{Definition of Networked Collaborative Agent Health}
The object of analysis in this work is the task-relevant system of collaborating agents and supporting network infrastructure. Software agents act through digital interfaces without a physical sensorimotor body in their modeled boundary; embodied agents combine computation
and a physical body in a perception–decision–action loop. The management boundary follows functional dependencies, covering each participant, its communication paths, shared services, and other agents needed for its role. It changes with tasks, roles, and collaborators.

Within this boundary, we define networked collaborative agent health as the capacity of agents to sustain their assigned functions and coordinated operation under specified tasks and operating conditions, while their actions satisfy applicable operational and safety constraints. This definition covers both individual operation and the relationships required for joint execution. Task completion alone is insufficient when resources deteriorate, inputs become unreliable, or actions undermine other participants. Health is therefore task- and role-dependent because the required capabilities of agents vary with their responsibilities and environment. It is state-dependent, because internal resources and information can deteriorate before visible performance loss. It is constraint-dependent, because achieving an objective does not establish appropriate behavior. It is also relational because local operation can depend on timely information, compatible commitments, and resources elsewhere in the collaborative system.

\subsection{Three-Dimensional Health Perspective}
Bodily, cognitive, and behavioral health describe operational foundations, information processing, and actions. These dimensions apply both to an agent's own operation and its interactions with peers and shared infrastructure. 

1) \textbf{Bodily health}: foundations of reliable operation.

Bodily health concerns whether the computational, physical, and communication foundations supporting an agent remain sufficiently available, stable, and reliable for its assigned role. For both software and embodied agents, these foundations include computational resources, runtime services, and communication or service interfaces, as applicable to their roles. Embodied agents additionally require sensors, actuators, power supplies, and control hardware. In collaborative operation, agents may also rely on remote computing services and shared communication infrastructure. Intermittent connectivity or resource contention can limit several participants without defects in their local components. Bodily health therefore encompasses gradual degradation and resource limitations, including those that precede an observable failure.

2) \textbf{Cognitive health}: quality of understanding and decision-making.

Cognitive health concerns whether an agent can form an adequate understanding of its task and environment and use this understanding to make appropriate decisions. For both software and embodied agents, this may include knowledge and memory consistency, instruction interpretation, reasoning, and planning. Embodied agents also concerns whether sensor-based perception and state estimation provide adequate basis for physical action. Functioning infrastructure can coexist with outdated knowledge, inaccurate estimates, or invalid plans. Networked collaboration adds dependence on peer information and assumptions about others’ states and commitments. Cognitive health consequently depends on how agents interpret, validate, and use shared information, including how they handle delayed, incomplete, or conflicting inputs. Different views are compatible with healthy operation when they satisfy the agreement requirements of the shared task.

3) \textbf{Behavioral health}: appropriate individual and coordinated action.

Behavioral health concerns whether executed actions remain consistent with authorized objectives, operational constraints, and safety requirements. It assesses how capabilities are used, including digital operations and communication in both agent forms, as well as movement and physical interaction in embodied agents. Collaboration adds obligations concerning task precedence, handovers, resource reservations, and commitments to other participants. An action may advance a local objective while obstructing joint progress or breaching an agreed allocation. Conversely, an agent with degraded resources may behave appropriately by reducing its workload or requesting assistance, provided that its response satisfies the applicable safety, timing, and coordination requirements.

\subsection{Collaborative Dependency}

Collaborative dependencies describe how agents rely on other participants and shared infrastructure to sustain joint operation. Information, task, and resource dependencies are distinguished by what collaboration requires, and each type may involve more than one health dimension. 

Information dependencies arise when agents consume observations, estimates, or plans supplied by others. Relevant requirements concern meaning, correctness, freshness, and consistency for the consuming task. Successful message delivery alone does not establish decision validity. Task dependencies arise when one participant relies on another's commitment, acknowledgment, or completion. Healthy coordination requires compatible assignments and task states, satisfied prerequisites, and timely handovers. Local feasibility does not guarantee collaborative readiness. Resource dependencies arise when agents share computation, communication capacity, services, or physical resources. Their requirements concern availability, sufficient capacity, consistent reservations, and compatible concurrent use. A shared-resource problem can produce similar symptoms across agents. Satisfactory local observations do not establish that collaborative requirements are met.

\section{A Health Management Framework for Networked Collaborative Agents}
\begin{figure*}[t]
    \centering
    \includegraphics[width=0.83\linewidth]{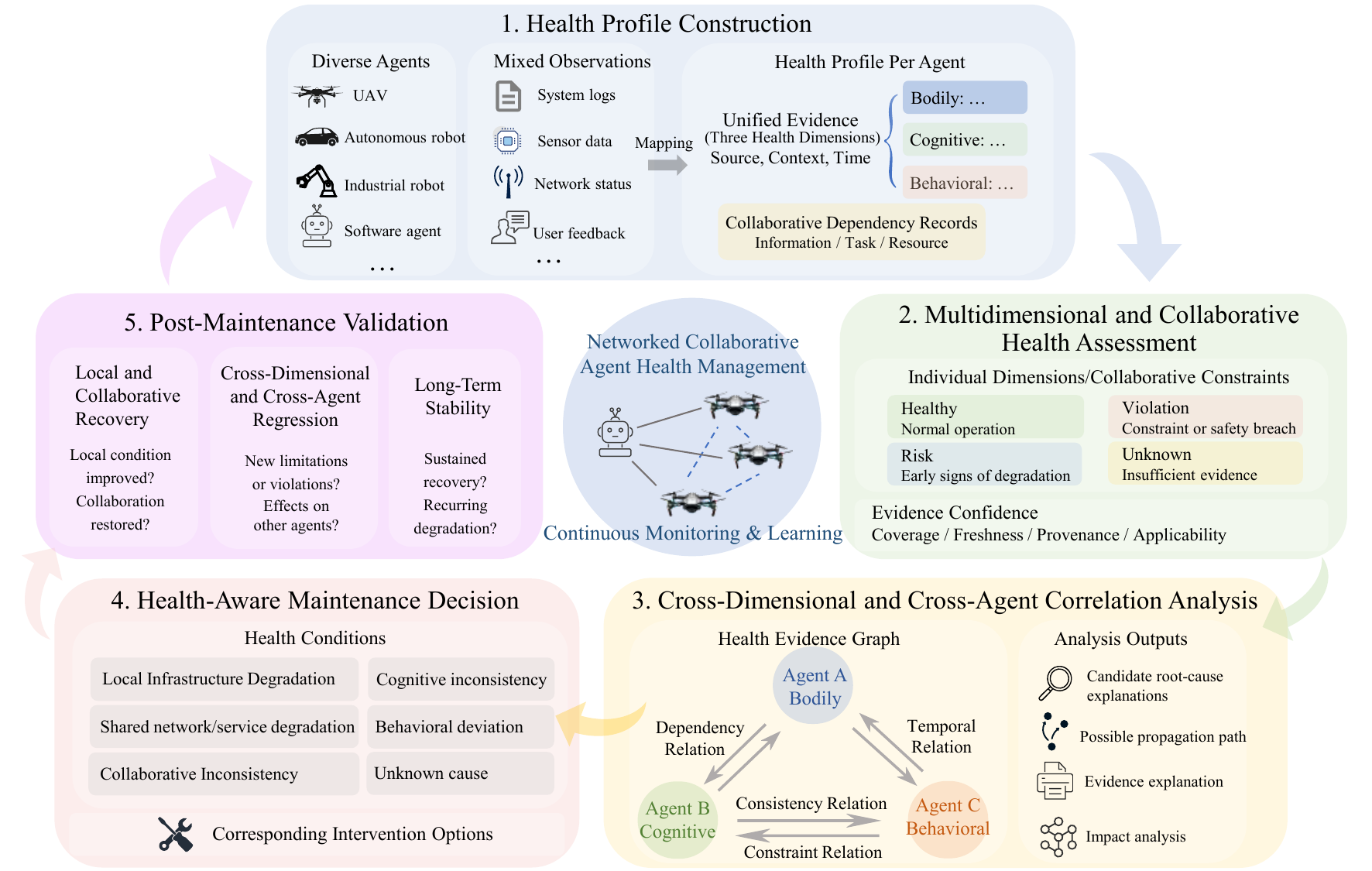}
    \caption{ The five-stage closed-loop framework for networked collaborative agent health management.
    }
    \label{fig:health_management_framework}
\end{figure*}

A complete health management should determine how healthy an agent is, why its health changes, what interventions should be applied, and whether these interventions restore reliable operation. For networked collaborative agents, this requires relating local observations to information, task, and resource dependencies under dynamic operating conditions. Therefore, we propose NCAHM that connects individual conditions with collaborative dependencies and transforms interdependent heterogeneous observations into health understanding, diagnostic explanations, and maintenance decisions. As illustrated in Fig.~\ref{fig:health_management_framework}, the framework contains five stages:

\begin{enumerate}
    \item \textbf{Health profile construction:} 
    organizing heterogeneous observations and inter-agent dependencies into structured health information.
    
    \item \textbf{Multidimensional and collaborative health assessment:} 
    evaluating individual health dimensions and collaborative requirements while accounting for evidence sufficiency.
    
    \item \textbf{Cross-dimensional and cross-agent correlation analysis:} 
    connecting abnormal observations to candidate origins, possible propagation paths, and affected agents.
    
    \item \textbf{Health-aware maintenance decision:} 
    selecting interventions according to health conditions and their collaborative consequences.
    
    \item \textbf{Post-maintenance validation:} 
    verifying individual recovery, restored collaboration, and sustained operation.
\end{enumerate}

NCAHM views health as an evolving condition shaped by agent capabilities, operating contexts, and collaborative dependencies. These stages form a continuous loop in which assessment and maintenance are revised as new evidence becomes available.

\subsection{Health Profile Construction}

A common health description shares an interpretation structure, not identical metrics. Each agent’s health profile contains its identity, separate evidence collections for bodily, cognitive, and behavioral health, and references to relevant collaborative dependency records. This structure makes local observations interpretable to other participants or a health manager while preserving domain-specific measurements.

Each evidence record specifies the health dimension, evidence source (the observed component), observed state, context, and temporal information. Context includes the task, operating conditions, and constraints under which the observation is made. Each collaborative dependency record specifies the participating agents and shared resources, dependency type, and collaboration requirements, together with the applicable task context, version, and validity conditions. Common identifiers and applicable versions let multiple profiles reference the same dependency. Profiles change with tasks, roles, and observations, supporting consistent interpretation across agents and enabling later health assessment, correlation analysis, and maintenance reasoning.

\subsection{Multidimensional and Collaborative Health Assessment}

\begin{table}[t]
\caption{Health states for assessing each health dimension and
collaborative constraint.
}
\label{tab:health_state}
\centering
\begin{tabular}{p{1.1cm}p{6.8cm}}
\hline
\textbf{State} & \textbf{Meaning}
\\
\hline

Healthy &
Current evidence satisfies expected requirements
\\

Risk &
Degradation trends exist but explicit failure has not occurred
\\

Violation &
Task objectives or constraints are not satisfied
\\

Unknown &
Available evidence is insufficient for reliable judgment
\\

\hline
\end{tabular}
\end{table}

Assessment determines whether individual agents and their collaborative relationships satisfy current task and operating requirements. Instead of using a single aggregated health score, we introduce a multidimensional and collaborative health assessment model. For each health dimension and collaborative constraint, the framework produces:

\begin{itemize}
    \item \textbf{Health state:} the current condition of the dimension or collaborative constraint;
    \item \textbf{Evidence confidence:} whether available observations are sufficient for reliable judgment.
\end{itemize}

Table~\ref{tab:health_state} summarizes four assessment outcomes. Evidence confidence reflects the coverage, freshness, provenance, and applicability of the observations supporting each judgment. Additional confidence is essential because agents often operate under incomplete observability. A lack of detected problems should not automatically imply a healthy state. Four examples illustrate the advantages of the proposed assessment model.

Handling differences across health dimensions. A mobile robot with declining battery capacity may slow down and share its workload with peers while still completing its tasks. If perception and planning remain reliable and execution satisfies safety and coordination requirements, the model assesses bodily health as Risk, and cognitive health, behavioral health and collaborative constraint state as Healthy. This preserves degradation evidence without misclassifying appropriate adaptation.

Handling insufficient evidence. A scheduling agent may pass resource and interface checks, while delayed profiles leave the validity of its peer-state inputs and resulting assignments unverified. The model classifies cognitive health as Unknown. Because compatibility with peers’ commitments cannot be established, the collaborative assessment also returns Unknown. This prevents normal response times from being interpreted as sufficient evidence of reliable decisions, appropriate actions, and compatible coordination.

Handling task noncompletion with appropriate behavior. A robot may leave a joint delivery unfinished because an upstream agent misses the handover deadline. If its resources and decisions remain reliable and waiting satisfies its role-specific task and safety requirements, all three individual dimensions are assessed as Healthy, but the missed handover deadline violates the collaborative constraint. This distinguishes healthy individual operation from an unmet collaborative requirement that a task-completion metric cannot explain.

Handling normal metrics with hidden collaborative risks. A scheduling agent may maintain normal throughput while using an invalid reservation version to issue overlapping assignments for an exclusive resource. With resource and interface requirements satisfied, bodily health is assessed as Healthy. Using task-invalid information and issuing conflicting assignments yield cognitive and behavioral Violation states, respectively; the assignments also violate the shared-resource allocation constraint. The model thus reveals cognitive, behavioral, and collaborative problems despite normal local throughput.

\begin{table*}
\caption{
Example Maintenance Actions for Different Agent Health Conditions.
}
\label{tab:maintenance_strategy}
\centering
\begin{tabular}{p{4.5cm}p{10.2cm}}
\hline
\textbf{Health Condition} & \textbf{Possible Intervention}
\\
\hline

Local infrastructure degradation &
Recovery, recalibration, component replacement
\\

Cognitive inconsistency &
Knowledge correction, state reconciliation, replanning
\\

Behavioral deviation &
Constraint enforcement, supervision, policy adjustment
\\

Collaborative inconsistency &
Reconcile commitments and reservations; coordinate task reassignment or handover
\\

Shared network/service degradation &
Resource reallocation, service recovery, or an available alternative communication path
\\

Unknown cause &
Additional observation or human escalation
\\

\hline
\end{tabular}
\end{table*}

\subsection{Cross-Dimensional and Cross-Agent Correlation Analysis}
Assessment identifies abnormal states but does not explain their origins, which may lie in other dimensions or agents. Therefore, we introduce cross-dimensional and cross-agent correlation analysis to construct evidence-supported explanations. NCAHM represents health evolution as an evidence graph, where nodes contain health evidence and links describe relationships among observations. Four evidence relationships are considered:

1) \textbf{Temporal relationship}. Temporal information helps identify possible sequences of state changes within and across agents. For example, inaccurate state reports may affect another agent’s planning and actions. Observation and reception times help trace these changes, with communication delays and clock uncertainty taken into account. It should be noted that temporal order alone does not prove causality.

2) \textbf{Module dependency relationship}. Local module dependencies connect sensing, information processing, planning, and execution. Information, task, and resource dependencies across agents create potential paths of influence. For example, agents consume peer observations, await upstream task completion, and share communication or computing resources. 

3) \textbf{Consistency relationship}. Inconsistent internal states include outdated memory, inconsistent environment models, or incompatible software versions. In networked collaboration, consistency analysis also examines shared information, task assignments, and resource reservations across agents. Conflicting task states or commitments can disrupt coordination even when local performance appears normal. 

4) \textbf{Constraint relationship}. Violations of safety boundaries, authorization requirements, or mission objectives reveal
individual abnormal behaviors. In collaborative settings, even locally successful actions may bypass task prerequisites, cause missed handover deadlines, or conflict with shared-resource reservations.

Based on these relationships, the framework generates candidate explanations according to supported evidence rather than forcing a single root cause. For example, a robot’s navigation deviation may reflect local sensor degradation, outdated environment information, or faulty planning; alternatives include stale peer-state inputs, conflicting scheduler assignments, or delayed updates through a degraded communication service. Retaining candidate explanations accommodates interacting factors and incomplete observations, allowing local abnormalities and their collaborative effects to be examined together.

\subsection{Health-Aware Maintenance Decision}

Different health conditions require different interventions, as summarized in Table~\ref{tab:maintenance_strategy}. Selection considers four factors: expected benefit, intervention cost, possible side effects, and confidence in the diagnosis. Expected benefit concerns improvements in the agent’s health and the fulfillment of collaborative requirements. Intervention cost includes maintenance time, communication and computation overhead, and disruption to dependent tasks. Possible side effects include inconsistencies in shared information, conflicting commitments, or excessive workloads on other agents. Confidence in the diagnosis reflects how strongly the available evidence supports the candidate explanation used to select the intervention.  

\subsection{Post-Maintenance Validation}

Recovery should not be declared simply because an abnormal symptom disappears. Post-maintenance validation needs to evaluate three aspects.

Local and collaborative recovery. Validation checks whether the original condition has improved to the required level and whether the affected dependencies support the current task. Restored communication, for example, must be accompanied by checks of information validity, compatible task states, and handover readiness where relevant. 

Cross-dimensional and cross-agent regression check. An intervention can introduce problems in other dimensions or participants. Validation therefore reassesses the three health dimensions and relevant dependencies of the intervention target and affected agents. For example, transferring work away from one robot may increase resource demands or create reservation conflicts at another. 

Long-term stability verification. Some interventions only provide temporary improvement. A healthy recovery should maintain stable operation under similar conditions. Therefore, the final stage returns the networked collaborative agents to continuous monitoring. The closed-loop process transforms agent health management from reactive failure handling into continuous lifecycle management.

\section{Framework Advantages and Method Contributions}
NCAHM relates bodily, cognitive, and behavioral health to the dependencies supporting networked collaboration. It provides a common basis for interpreting heterogeneous evidence, assessing individual and collaborative conditions, explaining abnormalities, and evaluating maintenance consequences.

\textbf{Applicability across agent types}. 
NCAHM provides a common health-management representation for software and embodied agents while retaining role- and domain-specific criteria. Health profiles integrate three-dimensional observations with dependency records, capturing individual and collaborative conditions. Shared semantics enable cross-agent interpretation, which provides a reusable foundation for monitoring and maintenance across diverse tasks and operating conditions.

\textbf{More informative health judgments}. 
Distinguishing operational capability, decision quality, and behavioral compliance exposes risks that a single performance metric can conceal. Collaborative assessment further identifies incompatible commitments or unmet prerequisites when local checks pass. These distinctions clarify why similar task outcomes require different management decisions. Explicit uncertainty prevents missing or stale evidence from being misclassified as healthy operation while preserving confirmed violations.

\textbf{Traceable diagnostic reasoning}. 
Correlation analysis connecting abnormalities across dimensions and agents helps to distinguish observed symptoms from potential causes. Candidate explanations link state changes and downstream effects to supporting evidence, to identify possible propagation, shared network or service failures, or interacting factors. When evidence is incomplete, retaining alternative explanations supports targeted intervention without overstating causality.

\textbf{Closed-loop health management}. 
NCAHM links maintenance decisions to their individual and collaborative effects. Interventions consider dependent agents and shared tasks, while validation distinguishes direct recovery from recovery via backup agents or task reassignment. Post-maintenance evidence identifies residual issues, cross-agent or cross-dimensional side effects, and recurring degradation. Feeding the evidence back into health representation supports subsequent decisions as conditions change and provides a basis for checking whether improvements persist.

\section{Case Study}
We evaluate NCAHM in a networked warehouse system with software scheduling agents and embodied mobile-robot agents. Each robot performs assigned transport tasks using its navigation and motion-execution functions. Scheduling agents manage task assignments, shared observations, and passage reservations. Collaboration requires consistent information, compatible commitments, and nonconflicting resource use. The experiments use a ns-3/Python co-simulation platform where ns-3 models wireless message delivery and communication delay, while Python implements robot motion, path planning, task coordination, and health management. The warehouse contains fixed shelves, pickup/delivery stations, restricted zones, and a shared passage, where robots complete interdependent transport tasks under the scheduler's coordination while satisfying speed, spatial-safety, and shared-resource constraints. This case evaluates how a multidimensional perspective and collaborative dependencies inform assessment and maintenance in a representative coordination architecture.

Eight evaluation scenarios cover normal operation, network degradation, sensor degradation with safe slowdown, outdated maps, missing cognitive evidence, unsafe shortcuts, inconsistent shared information, and conflicting reservations. Each episode involves multiple interdependent start--pickup--delivery tasks with a predefined time limit. Observations include joint task success, completion time, network delay, packet delivery ratio, sensor quality, localization confidence, map-version consistency, cognitive-evidence availability, restricted-zone violations, shared-information consistency, and reservation compatibility. Network degradation affects inter-agent communication; sensor degradation reduces localization confidence and triggers slower motion. Outdated maps introduce local cognitive inconsistency; missing evidence limits monitoring with normal internal operation; and shortcuts permit efficient but prohibited movement. Inconsistent shared information creates discrepancies between source observations and downstream inputs, while conflicting reservations allocate overlapping intervals for exclusive passage.

We first compare five progressively extended assessment views: performance only, performance plus bodily observation, performance plus bodily and cognitive observation, individual three-dimensional assessment, and NCAHM. Table~\ref{tab:assessment_results} presents a progression in classification accuracy from 12.50\% to 92.92\%, with recall increasing from 25.00\% for performance-only assessment to 95.28\% for NCAHM. The latter also achieves 90.72\% precision and a 91.79\% F1 score. Its advantage over individual assessment comes from detecting shared information inconsistencies and conflicting reservations using the same profiles. Successful task execution can therefore conceal individual health problems, while locally valid states can still violate collaborative constraints.

\begin{table}[t]
\centering
\scriptsize
\setlength{\tabcolsep}{2.2pt}
\caption{Health Assessment Performance with Progressively Expanded Observation.}
\label{tab:assessment_results}
\begin{tabular}{>{\centering\arraybackslash}p{0.43\columnwidth}cccc}
\hline
Views                & \begin{tabular}[c]{@{}c@{}}Classification\\Accuracy\end{tabular} & \multicolumn{1}{l}{Precision} & Recall & F1 score  \\ 
\hline
Performance only        & 12.50 & 3.57  & 25.00 & 6.25  \\
+Bodily observation     & 30.42 & 19.23 & 36.94 & 20.82 \\
+Cognitive observation  & 55.42 & 49.35 & 70.28 & 54.69 \\
+Behavioral observation & 67.92 & 77.11 & 78.61 & 70.29 \\
NCAHM                   & 92.92 & 90.72 & 95.28 & 91.79 \\
\hline
\end{tabular}
\end{table}

\begin{table}[t]
\centering
\scriptsize
\setlength{\tabcolsep}{2.2pt}
\caption{Task Completion and Health Recovery Under Five Maintenance Policies.}
\label{tab:maintenance_results}
\begin{tabular}{ccccc}
\hline
                          & TCR(\%)   & \multicolumn{1}{l}{VCR}(\%) & HRR(\%)  & \begin{tabular}[c]{@{}c@{}}Avg. Completion \\Time(s)\end{tabular}  \\ 
\hline
Generic Restart      & 79.17  & 54.17 & 0.00  & 35.94 \\
Infrastructure-Based & 87.50  & 62.50 & 23.81 & 35.40 \\
Symptom-Based        & 87.50  & 62.50 & 0.00  & 38.23 \\
Individual-Based     & 87.50  & 62.50 & 66.67 & 38.20 \\
NCAHM                & 100.00 & 75.00 & 95.24 & 40.38 \\
\hline
\end{tabular}
\end{table}

We also examine five maintenance policies under network, sensor, cognitive, behavioral, and cross-agent abnormalities: Generic Restart, Infrastructure-Based, Symptom-Based, Individual-Based, and NCAHM. They respectively restart execution, repair bodily problems, mitigate symptoms through retries or replanning, perform local three-dimensional repair, and extend local repair with cross-agent coordination. Task completion rate (TCR), violation-free completion rate (VCR), and stable health recovery rate (HRR) distinguish task progress from actual recovery. In Table~\ref{tab:maintenance_results}, NCAHM achieves 95.24\% HRR versus 66.67\% for Individual-Based maintenance, alongside 100\% TCR and 75.00\% VCR, with violations incurred before recovery counted. Its average completion time is 40.38 s, compared with 38.20 s for Individual-Based maintenance. The intended benefit is broader recovery coverage: completing a task, even efficiently, does not establish that local health problems and collaborative inconsistencies have been resolved.

\section{discussion, challenges, and future directions}

This section examines these challenges through three research directions: knowledge adaptation, evidence trustworthiness, and shared benchmarks.

\textbf{Continual learning and transfer of health knowledge}.
Networked collaborative agents may update their policies, tools, and partners, raising the question of which health knowledge remains valid. Future research should investigate continual and transfer learning to reuse validated diagnostic and maintenance experience across agent versions and team configurations. The challenge is distinguishing intended behavioral changes from degradation, especially when one participant’s update alters its peers’ observations. Adaptation should retain knowledge of rare failures and respect task requirements. Evaluation should examine learning with limited fault labels, harmful transfer between incompatible roles, and diagnostic reliability loss in previously encountered conditions.

\textbf{Trustworthy health evidence in open agent networks}. 
Health management in open agent networks must consider reports from compromised participants or monitoring services. Source authentication establishes identity but does not verify health claims. Future research should investigate independent observations and evidence fusion that remains reliable under false or coordinated reports. The challenge is distinguishing agent failures from profile errors or manipulation, particularly when separate profiles share an origin. Research should characterize trusted evidence and network redundancy needed for reliable assessment, quantify false health assurances and fault misattribution, and evaluate generalization to unfamiliar teams under realistic dependencies.

\textbf{Shared benchmarks for collaborative health management}. 
Shared benchmarks could support comparisons of management methods across heterogeneous collaborative systems. Future testbeds should provide explicit task requirements, verifiable health outcomes, and controlled observation access for each method. Scenarios should cover individual degradation, collaboration failures among locally healthy agents, shared service disruptions, and task recovery through replacement participants. Common protocols should assess individual and collaborative health judgments, diagnostic accuracy, and recovery under comparable observation and intervention budgets. The challenge is establishing reference outcomes despite partial observability of internal states.

\section{conclusion}

This article presented NCAHM, linking bodily, cognitive, and behavioral health with collaborative dependencies. It combines multidimensional collaborative assessment, cross-dimensional/agent analysis, and targeted interventions with post-maintenance validation to establish a closed-loop health management for reliable agent operation. We highlight its advantages such as informativeness and traceability. The networked warehouse study illustrates how the health perspective improves assessment coverage and guides targeted recovery. Continual knowledge transfer, trustworthy evidence, and shared benchmarks remain priorities for extending NCAHM.

\bibliographystyle{IEEEtran}
\bibliography{ref}

\section*{biographies}
\noindent {\bfseries Lusha Mo} is currently pursuing the Ph.D. degree in computer science and technology at Central South University, China.

\noindent {\bfseries Fengxiao Tang} is a Professor with Central South University, China, and a Distinguished Professor with Tohoku University, Japan. His research interests include UAV systems, IoT security, game theory, traffic control, and machine learning.

\noindent {\bfseries Ming Zhao} is a Professor with the School of Computer Science and Engineering, Central South University, China. His research interests focus on wireless networks.

\noindent {\bfseries Nei Kato} is a Distinguished Professor at Tohoku University and a Clarivate Highly Cited Researcher. His research covers networking, UAVs, IoT, and AI. He has served as Dean of GSIS and Editor-in-Chief of IEEE Internet of Things Journal.

\vspace{11pt}

\vfill

\end{document}